\documentclass[conference]{IEEEtran}
\IEEEoverridecommandlockouts
\usepackage{cite}
\usepackage{amsmath,amssymb,amsfonts}
\usepackage{algorithmic}
\usepackage{graphicx}
\usepackage{textcomp}
\usepackage{xcolor}
\usepackage{booktabs}
\usepackage{siunitx}
\usepackage[a4paper,colorlinks=true,
linkcolor=blue,citecolor=blue,
pdfauthor={Zhouning Liu and Liang Zhang},
pdftitle={Loss-Compensated Cavities for Quantum-Limited Precision Measurement: Linewidth Narrowing and Sensitivity Analysis},
pdfsubject={ },
pdfkeywords={ }]{hyperref}
\def\BibTeX{{\rm B\kern-.05em{\sc i\kern-.025em b}\kern-.08em T\kern-.1667em\lower.7ex\hbox{E}\kern-.125emX}}

\begin{document}

\title{Loss-Compensated Cavities for Quantum-Limited Precision Measurement: Linewidth Narrowing and Sensitivity Analysis}

\author{
\IEEEauthorblockN{Zhouning Liu\textsuperscript{1,2} and Liang Zhang\textsuperscript{3,*}}
\IEEEauthorblockA{\textsuperscript{1}Laboratory of Spin Magnetic Resonance, School of Physical Sciences,\\
University of Science and Technology of China, Hefei 230026, China\\
\textsuperscript{2}Anhui Province Key Laboratory of Scientific Instrument Development and Application,\\
University of Science and Technology of China, Hefei 230026, China\\
\textsuperscript{3}Institute of Quantum Sensing, Zhejiang University, Hangzhou 310027, China\\
Email: liangzhang23@zju.edu.cn}
\thanks{This work was supported in part by the National Key Research and Development Program of China under Grant 2023YFB3209900 and the Major Science and Technology Projects of Zhejiang Province under Grant 2026C01001. \textsuperscript{*}Corresponding author: Liang Zhang (e-mail: liangzhang23@zju.edu.cn).}
}

\maketitle

\begin{abstract}
The linewidth and quality factor  are one of the core parameters of a resonator, having a significant impact on the sensitivity and bandwidth, usually fixed by device loss $\kappa$ .
Gain--loss engineering could reduce $\kappa$, but in the established schemes the gain acts on the field that is eventually read out, so its noise is amplified with the signal and whether a narrower line resolves more remains unclear. 
Here, we analyze a cavity with a loss-compensation loop on a port with no active drive. Unlike feedback amplification, the loop does not enclose the readout port.
An input--output analysis shows that the effective damping is sufficiently reduced.
Furthermore, we derive the quantum Fisher information of a dispersive-coupled weak signal to be measured, yielding a Cram\'er--Rao bound. 
This compensation improves the measurement sensitivity, even considering the additional noise brought by the compensation circuit. 
We also calculate the enhancement of sensitivity under different conditions and obtain an equivalent effective dissipation critical point. 
In most cases, the sensitivity can be increased by more than one order of magnitude.
This scheme can be used not only for microwave cavities but also for other resonator systems, such as magnons, mechanical oscillators, acoustic cavities, optical cavities, and other platforms.
\end{abstract}


\section{Introduction}

The sensitivity of a passive resonant sensor is set by its linewidth $\kappa$. A dispersive shift of the resonance is transduced into a phase that accumulates over the photon dwell time $\tau=1/\kappa$, so that the smallest detectable shift scales with $\kappa$. Because $\kappa$ is fixed by the device loss, improving the sensitivity of an existing device means fabricating a better resonator. Gain--loss engineering offers an alternative, in which the effective damping of the mode, rather than the loss itself, is modified. Exceptional-point sensors are the most studied example of this approach in recent years, exploiting the enhanced response of a coupled non-Hermitian system tuned to a degeneracy \cite{wiersig2014enhancing,hodaei2017enhanced,chen2017exceptional,wiersig2020review}. Here we pursue a different route, loss compensation at a single dissipation port, in which a port of the cavity is bridged by a loop containing an amplifier and a phase shifter.

Gain--loss engineering raises the quality factor without changing the resonator, but in the schemes built so far the gain also acts on the signal. The three families differ mainly in how the loop is closed around the readout. The simplest one measures the output, amplifies it, and returns it to the mode, so that the noise of the amplifier is added to the field that carries the information \cite{cohadon1999cooling,courty2001quantum,tang2023pt}. A more elaborate one removes the detector by letting a pump drive the mode into oscillation, at the price of changing the observable, so that the sensitivity follows the phase noise of the loop and the nonlinearity above threshold \cite{jenkins2013selfoscillation,leeson1966simple,jiang2021floquet,barry2023ferrimagnetic}. The most refined one feeds the field back without any measurement, yet the loop still terminates on the readout channel \cite{rossi2018normal,ernzer2023optical,ebrahimi2026overcoming}. 
In all three the gain, or the pump, acts on the field that is eventually read, so a narrower line does not by itself give a better sensitivity, and none gives a criterion for when it does. Two lines of work come closer. The regenerative receiver \cite{armstrong1922regenerative} operates the same loop below threshold, so that the line narrows without oscillation, and the loss-compensated oscillators are driven to full compensation, where the spin ensemble replaces the cavity mode \cite{jiang2021floquet,jiang2022floquetamplification}. Neither, however, provides an analysis of what the dissipation reduction buys once the mode is kept below threshold and the probe response, rather than the oscillation, is the observable, and that is the question this work answers.

Here the loop is closed on a port that is not used for readout. Nothing is measured and no active drive is applied at the port. The novelty is structural rather than conceptual, since the gain enters only through the additional loss port, it produces and its added noise sets a fixed floor rather than one that grows with the gain. We call this dissipation-port compensation and keep the mode below its self-oscillation threshold, above which the probe response is lost. A gain element nevertheless adds noise, a phase-insensitive linear amplifier contributing at least half a quantum of input noise \cite{haus1962quantum,caves1982quantum,clerk2010introduction}, so that a narrower line need not improve the sensitivity. Near an exceptional point this tension has been analyzed with the added noise as a decisive constraint \cite{langbein2018no,lau2018fundamental,loughlin2024exceptional}, and clear gains appear only when the noise is engineered together with the response \cite{kononchuk2022exceptional,wang2026enhancement}, while the same trade-off sets the limits on the sensitivity of resonant sensors in general \cite{manzaneque2023resolution}. We do not settle that debate, but treat the dissipation-port loop exactly and ask a narrower question. For a given amplifier and probe strength, when does a compression of the damping improve the sensitivity rather than only reduce the bandwidth?

Three results follow. The first is an input--output theory of the compensated port, covering the effective damping rate, the reflection coefficient, and the noise budget of the intrinsic, probe, and loop channels. The second is a quantum Fisher information analysis that turns the responsivity and the noise budget into a Cram\'er--Rao bound and yields an explicit criterion, Eq.~(\ref{eq:13}), for when compensation improves the sensitivity. The third is the resulting scaling. Below the critical damping the estimation error decreases as $1/Q_\mathrm{eff}$ at unchanged probe power. The mechanism behind this scaling is the dwell time. The reflected probe noise, the intrinsic-loss noise, and the loop-injected noise are filtered by the same Lorentzian, so the common factor cancels in the signal-to-noise ratio and what survives is the dispersion slope, which steepens as $1/\kappa_\mathrm{eff}^{2}$. The size of the gain therefore does not enter the sensitivity directly. What matters is the damping it produces, and the loop noise, whose coefficient saturates at $\kappa_1\kappa_2$ as $G$ grows, adds a fixed floor rather than a gain-proportional one.

Section~II introduces the model, the effective damping rate, and the reflection coefficient. Section~III formulates the quantum Fisher information for a weak dispersive signal and derives the criterion and its scaling. Section~IV discusses the platforms in which the scheme could be implemented, the non-Hermitian lattices that cascaded compensated cavities could realize, and the limits of the model.

\section{Model: Cavity with a Loss-Compensated Port}
\label{sec:model}

\begin{figure}[!t]
\centering
\includegraphics[width=0.9\columnwidth]{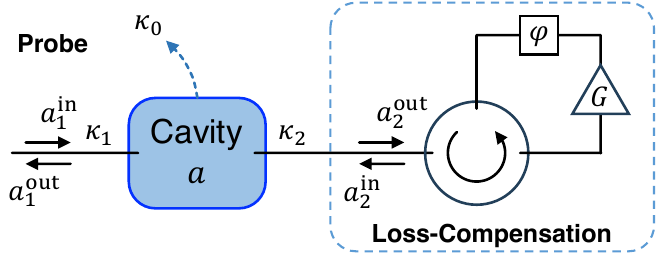}
\caption{Model of a loss-compensated cavity. The intrinsic loss of cavity mode $a$ is $\kappa_0$. The cavity is coupled to a probe port $\kappa_1$ and a loss-compensation port $\kappa_2$. The compensation loop contains a circulator, amplifier with gain $G$ and phase shift $\varphi$}
\label{fig:schematic}
\end{figure}

We consider a single cavity mode $a$ at frequency $\omega_0$ with intrinsic loss $\kappa_0$, as sketched in Fig.~\ref{fig:schematic}. The cavity is coupled to a probe port with coupling rate $\kappa_1$, and a loss-compensation port with coupling rate $\kappa_2$ connected to a loop consisting of a circulator, an amplifier with power gain $G$ and a phase shifter $\varphi$. The total cavity damping is $\kappa = \kappa_0+\kappa_1+\kappa_2$.


\begin{figure}[!t]
	\centering
	\includegraphics[width=0.9\columnwidth]{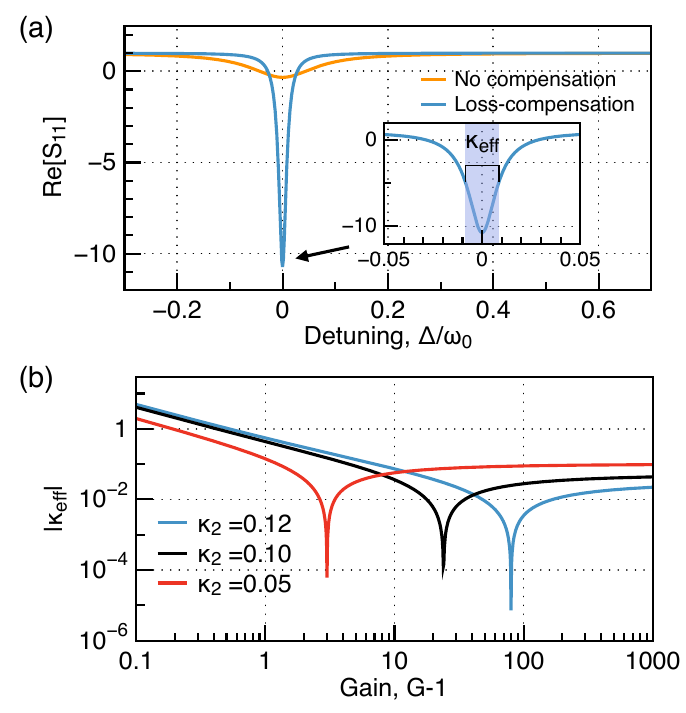}
	\caption{(a)Absorption spectrum $\mathrm{Re}(S_{11})$ of the loss-compensated cavity versus passive cavity. The parameter here is  $\kappa_0=0.05$, $\kappa_1=0.1$, $\kappa_2=0.1$, $G=50$. The inset shows the full width at half maximum is related to $\kappa_{\mathrm{eff}}$. (b). The relation between the gain $G$ and $\kappa_{\mathrm{eff}}$, for different condition $\kappa_2>\kappa_0+\kappa_1$, $\kappa_2\geq\kappa_1$ and $\kappa_2<\kappa_1$. The $\kappa_0$ and $\kappa_1$ here are the same as in (a).}
	\label{fig2:S11}
\end{figure}

The equation of motion for the intracavity field (quantum Langevin equation) reads
\begin{equation}
\dot{a} = -i\omega_0 a - \frac{\kappa}{2} a -\sqrt{\kappa_1}\,a_1^\mathrm{in} - \sqrt{\kappa_2}\,a_2^\mathrm{in}\,.
\label{eq:1}
\end{equation}
The standard input--output relations for each port are
\begin{equation}
a_i^\mathrm{out} = a_i^\mathrm{in} + \sqrt{\kappa_i}a.
\label{eq:2}
\end{equation}
The loss-compensation loop closes the second port by amplifying the output field and reinjecting it,
\begin{equation}
a_2^\mathrm{in} = \sqrt{G} e^{i\varphi} a_2^\mathrm{out} + \sqrt{G-1}\,e^{i\varphi} b_{\mathrm{in}}^\dagger\,,
\label{eq:3}
\end{equation}
where $e^{i\varphi}$ accounts for the total phase accumulated in the loop, being tunable by the phase shifter. The second term is the noise added by the amplifier. For a phase-insensitive linear amplifier, it enters through the conjugate (idler) mode, with the weight $\sqrt{G-1}$ \cite{caves1982quantum,clerk2010introduction}. Without loss of generality this noise is taken to be white, $\langle b_\mathrm{in}^\dagger(t)b_\mathrm{in}(0)\rangle=n_b\delta(t)$, with $n_b$ noise photons per unit bandwidth. Solving Eqs.~(\ref{eq:1}--\ref{eq:3}) in the frequency domain, the cavity field becomes
\begin{equation}
	\left[i(\omega_0-\omega) + \kappa_{\mathrm{eff}}/2\right] a
	+\sqrt{\kappa_1}\,a_1^\mathrm{in}
	=\frac{\sqrt{(G-1)\kappa_2}\,e^{i\varphi}}{\sqrt{G} e^{i\varphi}-1}\,
b_{\mathrm{in}}^\dagger,
	\label{eq:5}
\end{equation}
where the feedback loop is absorbed into an effective damping rate
\begin{equation}
\kappa_{\mathrm{eff}} = \kappa_0 + \kappa_1 - \frac{\sqrt{G} e^{i\varphi}+1}{\sqrt{G} e^{i\varphi}-1}\,\kappa_2.
\label{eq:4}
\end{equation}
The effective susceptibility of the cavity is $\chi(\omega) = 1/\left[i(\omega_0-\omega)+\kappa_{\mathrm{eff}}/2\right]$. Physically, the compensation loop partially cancels the damping seen through port 2. It returns to the cavity a fraction of the field that would otherwise be lost through that port, allowing the total damping to decrease. For large gain $G\to\infty$ and $e^{i\varphi}\sim 1$, the effective damping approaches the large-gain limit $\kappa_{\mathrm{eff}}\sim\kappa_0 + \kappa_1 - \kappa_2$. If we have a lossy port, $\kappa_2>\kappa_1$, the effective damping could be nearly vanished, at which point the linewidth tends to zero. Even the cavity may exceed its self-oscillation threshold when $\kappa_2>\kappa_0+\kappa_1$. In practice, we can adjust the gain to make the operating point slightly below this threshold, $0 < \kappa_{\mathrm{eff}} \ll \kappa_0$, maintaining a small but finite linewidth.

For the probe port $\kappa_1$, the output is
\begin{equation}
	a_1^\mathrm{out} = \frac{i\Delta + \kappa'_{\mathrm{eff}}/2}{i\Delta+\kappa_{\mathrm{eff}}/2}a_1^\mathrm{in}+ \frac{1}{i\Delta+\kappa_{\mathrm{eff}}/2}\frac{\sqrt{(G-1)\kappa_1\kappa_2}\,e^{i\varphi}}{\sqrt{G}e^{i\varphi}-1}b_\mathrm{in}^\dagger.
	\label{eq7:a_out}
\end{equation}
Here, $\Delta=\omega_0-\omega$ is the detuning and $\kappa'_\mathrm{eff}=\kappa_\mathrm{eff}-2\kappa_1$. The reflection coefficient of port 1 is obtained 
\begin{equation}
	S= \frac{i\Delta + \kappa'_{\mathrm{eff}}/2}{i\Delta + \kappa_{\mathrm{eff}}/2}.
	\label{eq:7}
\end{equation}
The real part of $S_{11}$ displays a Lorentzian dip whose linewidth is therefore $\Gamma = \mathrm{Re}[\kappa_{\mathrm{eff}}]$, shown in Fig.~\ref{fig2:S11}(a). 

The Fig.~\ref{fig2:S11}(b) indicates the variation of $\kappa_{\mathrm{eff}}$ with gain $G$. Under different conditions ($\kappa_2>\kappa_0+\kappa_1$, $\kappa_2\geq\kappa_1$ or $\kappa_2<\kappa_1$), $G$ can be adjusted to achieve a zero effective dissipation, resulting in very narrow spectral lines. It must also be pointed out that 
the $\kappa_{\mathrm{eff}}$ is usually negative before the optimal point, resulting in a $\pi$ phase difference between $a_1^{\mathrm{in}}$ and $a_1^{\mathrm{out}}$.

\begin{figure}[!t]
\centering
\includegraphics[width=0.9\columnwidth]{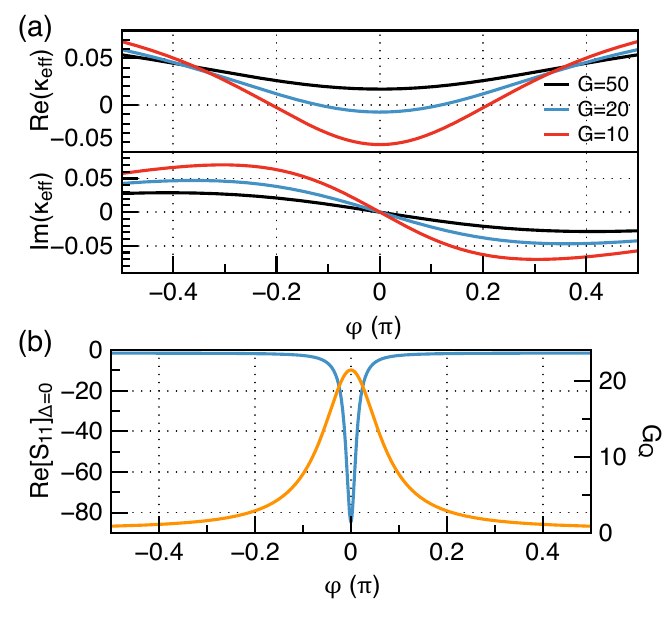}
\caption{Response of the cavity versus loop phase $\varphi$. (a) The real and imaginary parts of $\kappa_{\mathrm{eff}}$ versus the phase $\varphi$, with different gain $G$. (b)~On-resonance $\mathrm{Re}[S_{11}]$ (blue line) and effective Q-factor magnification ratio $G_Q$ (orange line) with $G=27$. The dissipation $\kappa$ parameters here is the same as in Fig.~\ref{fig2:S11} ($\kappa_0=0.05$, $\kappa_1=0.1$, $\kappa_2=0.1$)}
\label{fig3:phase}
\end{figure}

The loaded quality factor is
\begin{equation}
Q_{\mathrm{eff}} = \frac{\omega_0}{\mathrm{Re}[\kappa_{\mathrm{eff}}]}
= Q_0\cdot\frac{\kappa_0}{\mathrm{Re}[\kappa_{\mathrm{eff}}]},
\label{eq:9}
\end{equation}
i.e., the passive quality factor $Q_0=\omega_0/\kappa_0$ multiplied by the damping-compression. Note that the reflection coefficient in Eq.~(\ref{eq:7}) has the same functional form as for a passive cavity, but with the reduced effective damping. Hence the on-resonance response and the effective quality factor of $Q_\mathrm{eff}$ the loss-compensated cavity are both governed by $\mathrm{Re}[\kappa_{\mathrm{eff}}(G,\varphi)]$, the loop-phase dependence of which is shown in Fig.~\ref{fig3:phase}. At appropriate gain, the real part of $\kappa_\mathrm{eff}$ can approach 0 closely, thus obtaining a extreme equivalent Q factor enhancement $G_Q$.
Then we consider whether the $\kappa_{\mathrm{eff}}\sim0$ and the enhancement of and this effective Q-factor $Q_\mathrm{eff}$ can improve the cavity sensitivity in practice.

\section{Sensitivity Analysis}
\label{sec:sensitivity}

We now evaluate the sensitivity of a typical weak signal measurement in a dispersion-coupled condition. The dispersive coupled signal shifts the cavity resonant frequency, from $\omega_0$ to $\omega_0+\varepsilon$, adopted for a wide range of amplifier and sensor models. All the results above correspond to $\varepsilon=0$.

With the intrinsic noise $a_0^\mathrm{in}$ (e.g., thermal noise of cavity) taken into consideration, the output field at the probe port is written as $a_1^\mathrm{out}=M_0a_0^\mathrm{in}+M_1a_1^\mathrm{in}+M_bb_\mathrm{in}^\dagger$, where $a_0^\mathrm{in}$ denotes the intrinsic noise in the cavity, e.g., the thermal noise, $\langle (a_0^\mathrm{in})^\dagger a_0^\mathrm{in}\rangle=n_\mathrm{th}\delta(t)$. 

\begin{equation}
\begin{split}
M_0 &= \frac{-\sqrt{\kappa_0\kappa_1}}{i(\Delta+\varepsilon)+\kappa_{\mathrm{eff}}/2},~M_1 = \frac{i(\Delta+\varepsilon)+\kappa'_{\mathrm{eff}}/2}{i(\Delta+\varepsilon)+\kappa_{\mathrm{eff}}/2},\\
M_b &= \frac{\sqrt{(G-1)\kappa_1\kappa_2}\,e^{i\varphi}}{(\sqrt{G}e^{i\varphi}-1)\left[i(\Delta+\varepsilon)+\kappa_{\mathrm{eff}}/2\right]},
\end{split}
\label{eq:10}
\end{equation}
where $M_1$ is the reflection coefficient, same as Eq.~(\ref{eq:7}), $M_b$ the transfer of the loop, and $M_0$ the intrinsic-loss channel. The output is usually measured in quadratures for propagting bosonic modes, $q[\omega]=a[\omega]+a^\dagger[-\omega],~p[\omega]=-i(a[\omega]-a^\dagger[-\omega])$.

In the quadrature basis, Eq.~(\ref{eq:10}) becomes the input--output relations $q^{\mathrm{out}}=\sum_j(\mathrm{Re}M_j\,q_j-\mathrm{Im}M_j\,p_j)$ and $p^{\mathrm{out}}=\sum_j(\mathrm{Im}M_j\,q_j+\mathrm{Re}M_j\,p_j)$, $j=0,1,b$. Each channel is rotated by $\arg M_j$ and scaled by $|M_j|$ in phase space, and the mean output is $\langle q^{\mathrm{out}}\rangle=2\beta\,\mathrm{Re}M_1$, $\langle p^{\mathrm{out}}\rangle=2\beta\,\mathrm{Im}M_1$. The perturbation is read out through the derivative of the mean output amplitude,
\begin{equation}
\begin{split}
\frac{\partial\langle q^{\mathrm{out}}\rangle}{\partial\varepsilon}
&=2\,\mathrm{Re}\,\frac{i\kappa_1\beta}{\left[i(\Delta+\varepsilon)+\kappa_{\mathrm{eff}}/2\right]^{2}},\\
\frac{\partial\langle p^{\mathrm{out}}\rangle}{\partial\varepsilon}
&=2\,\mathrm{Im}\,\frac{i\kappa_1\beta}{\left[i(\Delta+\varepsilon)+\kappa_{\mathrm{eff}}/2\right]^{2}}.
\end{split}
\label{eq:resp}
\end{equation}
At resonance (at $\Delta=-\varepsilon,~\varphi=0$, where the two quadratures decouple) the response is carried by the $p$ quadrature alone and its magnitude is enhanced by $(\kappa_0+\kappa_1)^2/|\kappa_{\mathrm{eff}}|^2$ relative to the passive cavity. This quadratic dependence on the effective damping---as opposed to the linear dependence that a probe-amplitude signal would show---is the origin of the sensing advantage of the loss-compensated cavity.

We consider that the port 1 is driven by a weak coherent probe of amplitude $\beta$ on top of a noise background of occupancy $n_a$, $a_1^\mathrm{in}=\beta+\xi_{\mathrm{in}}$ with $\langle\xi_{\mathrm{in}}^\dagger(t)\xi_{\mathrm{in}}(0)\rangle=n_a\delta(t)$. Considering every input is an isotropic thermal state, the output covariance is isotropic as well, $\mathrm{Var}(q^{\mathrm{out}})=\mathrm{Var}(p^{\mathrm{out}})=V\equiv\sum_j|M_j|^{2}(2n_j+1)=2S_{\mathrm{out}}$ with $\langle\{\delta q,\delta p\}\rangle=0$, where the symmetrized noise spectral density referred to the probe port is
\begin{equation}
\begin{split}
S_{\mathrm{out}} &= \frac{N_\varepsilon}{\left|i(\Delta+\varepsilon)+\kappa_{\mathrm{eff}}/2\right|^{2}}\,,\\
N_\varepsilon &\equiv \left|i(\Delta+\varepsilon)+\kappa'_{\mathrm{eff}}/2\right|^{2}\!\left(n_a+\tfrac{1}{2}\right)+\kappa_0\kappa_1\!\left(n_\mathrm{th}+\tfrac{1}{2}\right)\\
&\quad + C_L\!\left(n_b+\tfrac{1}{2}\right),~
C_L \equiv \frac{(G-1)\kappa_1\kappa_2}{\left|\sqrt{G}e^{i\varphi}-1\right|^{2}}.
\end{split}
\label{eq:11}
\end{equation}
Here, $n_\mathrm{th}$ and $n_b$ denote the occupancies of the intrinsic bath and of the auxiliary (idler) mode of the amplifier, mentioned above. 
The reflected probe noise, the intrinsic-loss noise and the loop-injected noise are all filtered by the same narrowed Lorentzian $|i(\Delta+\varepsilon)+\kappa_{\mathrm{eff}}/2|^{2}$ that shapes the signal. The linewidth compression amplifies signal and noise alike, and only their ratio decides whether compensation is profitable. The unitarity identity $|M_1|^{2}+|M_0|^{2}-|M_b|^{2}=1$ holds exactly and guarantees that the output field obeys the canonical commutation relation.

The ultimate precision on $\varepsilon$ is set by the quantum Fisher information (QFI) of the output field \cite{giovannetti2004quantum}. For the sake of simplicity, we set $\varphi=0$ in the later part, which makes $\kappa_{\mathrm{eff}}$ purely real and optimizes sensitivity. The output is a displaced thermal state with covariance $V$, for which the QFI separates into a displacement and a covariance term \cite{weedbrook2012gaussian,zhang2019quantum,koch2022quantum},
\begin{equation}
F_\varepsilon=\frac{\left(\partial_\varepsilon\langle q^{\mathrm{out}}\rangle\right)^{2}+\left(\partial_\varepsilon\langle p^{\mathrm{out}}\rangle\right)^{2}}{V}+\frac{\left(\partial_\varepsilon V\right)^{2}}{V^{2}-1}\,.
\label{eq:19}
\end{equation}
The second term vanishes at the operating point $\Delta+\varepsilon=0$. 
When off-resonance, it contributes $\sim(\varepsilon/\kappa_{\mathrm{eff}})^{2}$ of the first term. The precision is therefore primarily set by the displacement term. On resonance and for a small shift, $\varepsilon\ll\kappa_{\mathrm{eff}}$, the $F_{\varepsilon}$ reduces to
\begin{equation}
\begin{split}
F_\varepsilon \simeq \frac{8\kappa_1^{2}\beta^{2}}{\kappa_{\mathrm{eff}}^{2}\,N_0}\propto{\kappa_{\mathrm{eff}}^{-2}},
~N_0 \equiv N_\varepsilon|_{\Delta+\varepsilon=0}.
\end{split}
\label{eq:22}
\end{equation}
with the estimation error saturating the Cram\'er--Rao bound, $\delta\varepsilon=F_\varepsilon^{-1/2}=\sqrt{V}/(2|\partial_\varepsilon\langle a_1^{\mathrm{out}}\rangle|)$. This $\kappa_{\mathrm{eff}}^{-2}$ scaling of $F_\varepsilon$ reproduces the behaviour found for exceptional-point amplifying sensors \cite{zhang2019quantum}, here for the first-order mode of the compensated port. The QFI carries the same Lorentzian factor as the responsivity of Eq.~(\ref{eq:resp}), so that compressing the damping improves the attainable precision, while the loop noise entering through $C_{\mathrm{loop}}(n_b+\frac{1}{2})$ only raises the noise floor and lowers the damping at which compensation begins to pay. The zero-point terms of Eq.~(\ref{eq:11}), moreover, keep $F_\varepsilon$ finite even for a cold cavity ($n_a,~n_\mathrm{th}<1$) driven at the amplifier quantum limit, so that the bound can be approached but not bypassed. This is the scaling of a first-order pole of the cavity response, whereas a second-order exceptional point would give $F_\varepsilon\sim|\varepsilon-i\delta|^{-4}$, the enhancement reported for exceptional-point amplifying sensors \cite{zhang2019quantum}, which can be realized in the cascaded cavities. In practice the divergence near threshold may be cutoff by the nonlinearity of the amplifier and by the phase noise of the sustaining loop. Since a phase jitter $\delta\varphi$ enters directly through $\frac12\partial\kappa_\mathrm{eff}/\partial\varepsilon$ and acts as an equivalent frequency error of $\bigl(\sqrt{G}\kappa_2/(\sqrt{G}-1)^{2}\bigr)\delta\varphi$, that is independent of the compression and therefore floors the attainable resolution.

On resonance, and for a shift small compared with the compensated half-linewidth, $\varepsilon\ll\kappa_{\mathrm{eff}}$, the minimimal measurable (i.e., the estimation error) is estimated to take the explicit form
\begin{equation}
\begin{split}
\delta\varepsilon \simeq \frac{\kappa_{\mathrm{eff}}\sqrt{N_0}}{2\sqrt{2}\,\kappa_1\beta}\propto \kappa_{\mathrm{eff}}\sqrt{N_0},
\end{split}
\label{eq:12}
\end{equation}
i.e., the resolution improves linearly with the enhanced quality factor $Q_{\mathrm{eff}}$ of Eq.~(\ref{eq:9}), at unchanged probe power---the standard scaling of a resonant frequency sensor, here obtained from the linewidth compression of the dissipation port. Comparing Eq.~(\ref{eq:12}) with the passive cavity, for which $\kappa_{\mathrm{eff}}\to\kappa_0+\kappa_1$, $\kappa'_{\mathrm{eff}}\to\kappa_0-\kappa_1$ and the loop noise is absent, the compensation improves the resolution whenever
\begin{equation}
\left|\kappa_{\mathrm{eff}}\right| < \kappa_{\mathrm{eff}}^{\mathrm{crit}} \equiv (\kappa_0+\kappa_1)\sqrt{N_\mathrm{p}/N_0},
\label{eq:13}
\end{equation}
where $N_\mathrm{p} \equiv \left|\frac{\kappa_0-\kappa_1}{2}\right|^{2}\!\left(n_a+\tfrac{1}{2}\right)+\kappa_0\kappa_1\!\left(n_\mathrm{th}+\tfrac{1}{2}\right)$ denotes the noise occupancies of passive cavity. When it is satisfied, the resolution is enhanced by the factor $|\kappa_{\mathrm{eff}}^{\mathrm{crit}}/\kappa_{\mathrm{eff}}|$, which grows as $1/\kappa_{\mathrm{eff}}\propto Q_{\mathrm{eff}}$ in the deep-compression limit.
 Compressing the damping is equivalent to lengthening the photon storage time $\tau=1/\kappa_{\mathrm{eff}}$, and a dispersive shift $\varepsilon$ is transduced into a phase through precisely this dwell time. The amplifier gain multiplies signal and noise alike and therefore cancels in the signal-to-noise ratio, so that the entire enhancement is carried by $\tau$, that is, by $Q_\mathrm{eff}$.

\begin{figure}[!t]
\centering
\includegraphics[width=0.95\columnwidth]{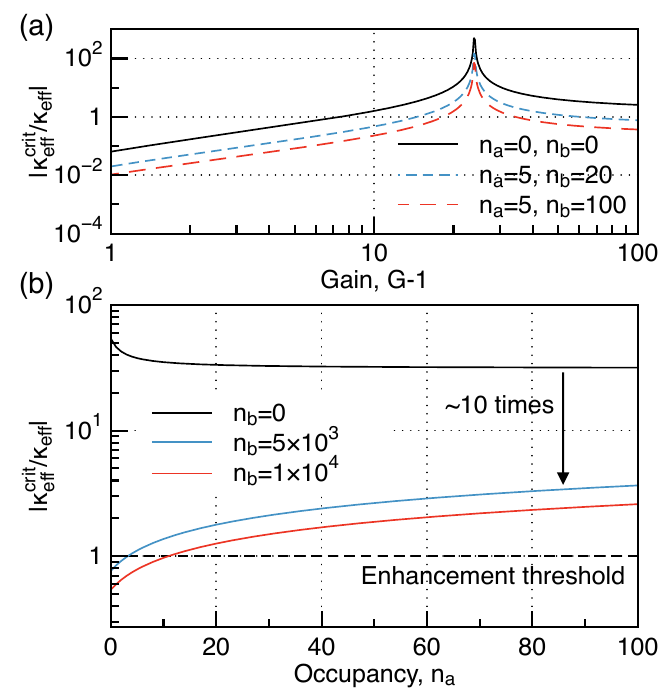}
\caption{Sensivitity enhancement $|\kappa_\mathrm{eff}^\mathrm{crit}/\kappa_\mathrm{eff}|$ for a frequency perturbation $\varepsilon$ ($\omega_0\to\omega_0+\varepsilon$), with the parameters $\kappa_0=0.05$, $\kappa_1=0.1$, $\kappa_2=0.1$. (a) The enhancement factor with differenet $n_a=0,\,5$ and amplifier noise $n_b=0,\,20,\,100$. There is a max at $G\simeq24.68$. (b) The enhancement factor versus the occupancy of port 1, $n_a$ with different $n_b$ and $G=26$.}
\label{fig4:sens}
\end{figure}

This enhancement will be discussed in three regime. At first, in the quantum-limited regime, with a vacuum probe $n_a\sim0$, a cold cavity $n_\mathrm{th}\sim0$ and a vacuum auxiliary in the loop $n_b\sim0$, e.g., a cavity in dilution refrigerator with a Josephson parametric amplifier‌, the damping can be brought below $\kappa_{\mathrm{eff}}^{\mathrm{crit}}$, which for the $\kappa$ parameters of Fig.~\ref{fig2:S11} gives a max enhancement $|\kappa_\mathrm{eff}^\mathrm{crit}/\kappa_\mathrm{eff}|$ exceeding 500 at $G\simeq24.68$. When the amplifier noise arises, the added loop noise entering through $C_{\mathrm{loop}}(n_b+\frac{1}{2})$ lowers $\kappa_{\mathrm{eff}}^{\mathrm{crit}}$, so that the noisier the amplifier the harder the damping must be compressed before any benefit appears, with max $|\kappa_\mathrm{eff}^\mathrm{crit}/\kappa_\mathrm{eff}|$ being  $150.82$ and $72.84$ for $n_b=20$ and $n_b=100$ at $n_a=5$. The enhancement is shown in Fig.~\ref{fig4:sens}(a).
A sufficiently noisy loop then pushes $\kappa_{\mathrm{eff}}^{\mathrm{crit}}$ below any attainable damping, leaving only a bandwidth reduction, the trade-off already identified in earlier loss-compensated and self-sustained sensing schemes \cite{jiang2021floquet,barry2023ferrimagnetic,guha2020force}. 
As the damping is compressed, finally, the mismatch factor saturates at $|\kappa'_{\mathrm{eff}}|\to2\kappa_1$, so that the reflected probe noise cannot be eliminated and sets the ultimate floor of the scheme. It is worth noting that the optimal operating point is not the smallest attainable damping but the largest damping still satisfying Eq.~(\ref{eq:13}), just below $\kappa_{\mathrm{eff}}^{\mathrm{crit}}$, since this preserves the widest measurement bandwidth, of order $\kappa_{\mathrm{eff}}$.

The enhancement of sensitivity decreases with the increase of $n_b$. However, under large $n_b$, this sensitivity enhancement may increase with $n_a$ grows in a dissipative detection port, as shown in Fig.~\ref{fig4:sens}(b). Although the enhancement with $n_b=5\times 10^3$ (blue line) and $n_b=1\times10^4$ (orange line) is about 10 times lowers than that with $n_b=0$ (black line). The cavity exceeds the threshold $|\kappa_\mathrm{eff}^\mathrm{crit}/\kappa_{\mathrm{eff}}|=1$, indicating a effective sensitivity enhancement. This is because for a passive cavity, a dissipative detection port usually leads to a poor sensitivity. This loss-compensation can greatly improve the measurement performance of this kind of cavities.


\section{Conclusion and Discussion}
\label{sec:conclusion}

In conclusion, we have presented an input--output analysis of a cavity with a loss-compensated dissipation port, covering the reduced effective damping rate, the quantum Fisher information, the minimal detectable signal and the critical point for sensitivity enhancement. 
The proposed loss--compensation is an inexpensive way to compress the resonance linewidth of a fixed passive cavity, leading to sensitivity enhancement for dispersive-coupled weak signal measurements. 
This enhancement is mainly due to the reduction of the effective dissipation of the cavity $\kappa_\mathrm{eff}$, but it is also affected by the amplifier noise $N_0$ in the compensation loop. So the benefit requires $\kappa_\mathrm{eff}$ to be compressed below a critical value $\kappa_\mathrm{eff}^\mathrm{crit}$. This feature holds true in both the quantum-limit regime and the noisy conditions.

Because the scheme needs only a resonance that is dispersively shifted by the measurand and a dissipation port that can be bridged by a loop with gain and phase, the same ingredients appear in several resonant platforms, and the analysis of Sections~II and~III carries over to them. In magnonics, a spin or magnon ensemble coupled to a microwave cavity forms a frequency-shift sensor whose resonance follows an external field \cite{zhang2014strong,huebl2013highcooperativity,tabuchi2014hybridizing,zhang2016cavitymagnomechanics}, and microwave feedback on such a cavity has been implemented \cite{ebrahimi2026overcoming}. In optomechanics the displacement-induced detuning of a cavity provides the same structure \cite{kippenberg2008cavity,aspelmeyer2014cavity}. In atomic magnetometry the spin precession is both the resonant mode and the quantity to be measured, and a pickup--amplifier--drive chain supplies the gain and the phase \cite{jiang2021floquet,barry2023ferrimagnetic}. In the Floquet maser the same chain reaches the full-compensation point $\kappa_2=\kappa_0+\kappa_1$ \cite{jiang2022floquetamplification}. Our fundamental analysis provides new insights into loss engineering and feedback scheme in these systems.
 In the magnetometric and maser implementations the loop is operated at or above the self-oscillation threshold, where the oscillation rather than the probe response becomes the observable, and in none of these platforms has the sub-threshold regime been treated from first principles. Equation~(\ref{eq:13}) supplies that treatment, and for such a platform it gives the damping below which compression becomes a gain in sensitivity, together with the gain and phase stability that the added noise of the amplifier demands. The scheme is unconditional, requiring no drive beyond the probe tone, no squeezing, and no modification of the resonator, Because the loop closes on a port that is not used for readout, it differs from coherent feedback applied across the readout channel \cite{rossi2018normal,ernzer2023optical}. 

This compensated cavities can also provide a research platform for non-Hermitian systems that have received more attention recently. The compensated cavity is a resonator whose complex eigenfrequency carries a tunable effective loss rate, cascading several such cavities with independently programmable gain and phase could realize coupled modes with engineered complex on-site potentials, i.e., generic non-Hermitian lattices---the resonator counterpart of synthetic-dimension lattices realized by dynamical modulation \cite{dutt2019experimental}. A passive cavity paired with a compensated one of equal and opposite loss forms a $\mathcal{PT}$-symmetric dimer with a programmable exceptional point \cite{bender1998realization,ruter2010observation}. 

In the future, we may have a full characterization of the loop phase noise and its effect on the sensitivity, a quantum-limited readout of the loss-compensated cavity, and the extension to other measurement in hybrid systems. Several factors lie outside the present model. The loop is treated as ideal---a circulator with perfect isolation, no delay, and unlimited amplifier bandwidth---so that gain and accumulated phase are the only loop parameters, and the operating point must remain below the amplitude threshold, where in a real device the response is cut off by the nonlinearity of the amplifier and by the loop phase noise. A device-level treatment would also include the impedance mismatch of the amplifier and the finite isolation of the circulator, which reintroduce an independent input at the compensated port.

\end{document}